\documentclass[11pt]{article}
\usepackage[margin=0.9in]{geometry}
\usepackage{iftex}
\ifPDFTeX
  \usepackage[T1]{fontenc}
  \usepackage[utf8]{inputenc}
  \usepackage{mathptmx}
  \usepackage[scaled=0.92]{helvet}
\else
  \usepackage{fontspec}
\fi
\usepackage{amsmath,amssymb,booktabs,graphicx,microtype,caption,subcaption,natbib,setspace,threeparttable,array,hyperref,xcolor,titlesec,float,placeins,longtable,pdflscape,tikz}
\usepackage{xurl}
\usetikzlibrary{arrows.meta,positioning,calc}
\hypersetup{colorlinks=true,linkcolor=black,citecolor=black,urlcolor=blue,breaklinks=true}
\titlespacing*{\section}{0pt}{13pt}{5pt}
\titlespacing*{\subsection}{0pt}{9pt}{4pt}
\title{\textbf{Engineered Price Integration and Locally Formed Trading:\\Evidence from Onchain Perpetuals}}
\author{Wen-Ting Wang\thanks{Institute of Statistics, National Chung Hsing University, 145 Xingda Rd., South Dist., Taichung City 402202, Taiwan (affiliation where the research was conducted). Email: \href{mailto:egpivo@gmail.com}{egpivo@gmail.com}. This research was supported by the National Science and Technology Council, Taiwan, under grant NSTC 113-2118-M-005-005-MY2.}}
\date{}

\begin{document}
\maketitle
\vspace{-1.5em}
\begin{abstract}
Onchain perpetuals trade currency and gold exposures continuously, while their reference markets keep session hours. Using 7.36 million trades in yen, euro, and gold perpetuals that share one reference architecture on one venue, we compare execution prices with external bid quotes; realized oracle updates are not observed. While the external market is open, trade-weighted median absolute premiums are 2.2 to 5.4 basis points. During closures, execution prices sit roughly two to six times further from the last external quote. Trading activity develops unevenly across the three contracts, and lagged reference-price events add little beyond the venue's own trading history.
\end{abstract}



\noindent\textbf{Plain Language Summary:} Some crypto derivatives let people trade currencies and gold at any hour, even when traditional markets are closed. We find that their execution prices stay close to traditional-market prices when those markets are open. During closures, prices move farther from the last available reference, while trading activity differs sharply across contracts. A price link can bring an external reference to a new venue without creating the same trading market there.

\section{Introduction}\label{introduction}

The markets that set the price of a currency or an ounce of gold keep trading hours. The foreign-exchange market closes from Friday evening to Sunday evening New York time, and the gold market adds a daily one-hour break. A growing set of onchain perpetual contracts gives exposure to these same assets but trades every minute of every day, with its price linked by design to quotes from the external market. When that market is open, the link has a live price to follow. When it is closed, the contract keeps trading while the price it is linked to stands still. This paper asks what such a contract trades at in each case: how closely its execution prices follow the external reference while the reference market is open, and how far they move from the last external price while it is closed.

The question is one of derivative contract design. A perpetual contract has no expiry and no delivery. Its price is held near the underlying by funding payments computed against a reference price, alongside arbitrage and trading activity, so the contract's reference-price architecture --- documented reference feeds, an oracle input written onchain, and the session and fallback rules built on them --- plays a central role in its design. For the yen, the euro, and gold, those reference prices are formed in established external markets that keep session hours, while the derivative venue trades continuously, so the same architecture must operate both with a live reference and with a stale one. Trading outside the primary market's hours is not new: after-hours equity trading is thin and its price discovery less efficient than during regular hours, yet it still produces significant price discovery \citep{barclay2003}. What is different here is that the venue trading through the closure is institutionally separate from the market that forms the reference price. The external market cannot receive the venue's order flow, so during a closure the venue's prices form without a live reference and without feeding back into it.

We study three perpetual contracts --- on the yen, the euro, and gold --- that share one deployer and one documented reference architecture on a single onchain venue. Using 7.36 million trades between February and July 2026, we compare each trade's price with the external bid quote, separately for hours when the external market is open and closed. During open sessions the trade-weighted median absolute premium is 2.2 basis points for the euro, 4.3 for the yen, and 5.4 for gold. During closures, execution prices sit roughly two to six times further from the last external quote, depending on the contract and the type of closure, and by amounts that differ widely from one weekend to the next.

A second theme is how trading on the venue responds when the reference price moves sharply. On 30 July 2026 USD/JPY fell about 1.3 percent within ten minutes and roughly 3 percent across the surrounding hours, while trading on the yen perpetual rose from a pre-episode median near ten distinct trades per five-minute bin to more than a thousand (Figure~\ref{fig:motivation}). The external reference moved sharply while trading on the yen perpetual surged; because realized oracle updates are not observed, the episode shows the two coinciding, not how the contract's price followed the reference. The episode falls after the estimation sample, which ends at 30 July 2026 00:00 UTC, and is excluded from it; a likelihood check conditional on the fitted ordinary model is reported in the Internet Appendix.

Two terms organize the paper. \textbf{Engineered price integration} is the institutional architecture through which a destination contract is deliberately linked to an externally formed reference-price process: documented reference feeds, relayer and oracle logic, and session or fallback rules.\footnote{Hyperliquid, \emph{HIP-3: Builder-Deployed Perpetuals}, \url{https://hyperliquid.gitbook.io/hyperliquid-docs/hyperliquid-improvement-proposals-hips/hip-3-builder-deployed-perpetuals}, retrieved 15 August 2026; Hyperliquid, \emph{HIP-3 Deployer Actions}, \url{https://hyperliquid.gitbook.io/hyperliquid-docs/for-developers/api/hip-3-deployer-actions}, retrieved 15 August 2026.} It is a common feature of the contracts we study, not a treatment that varies across them. \textbf{Locally formed trading} is the trading process that emerges on the destination venue itself: the prices at which it executes, its activity intensity, participation, persistence, and dependence on external reference-price variation. ``Local'' is venue-relative, not geographic, since the venue is globally accessible; ``formed'' describes what the data show, that activity develops on the venue and differs sharply across contracts, not a model of trader entry or liquidity provision.

A linked contract does not begin with the trading process that forms around its price. Traders, collateral, margin rules, fee schedules, liquidity providers, and the habits of a trading day are properties of the destination venue, and none can be written into a contract by a relayer. Importing a reference price for an internationally traded exposure therefore need not import the trading process that surrounds it.

The three contracts do different work in the comparison. The yen is the exposure whose reference market produced the dislocation above. The euro is a same-asset-class comparison at materially lower reference amplitude. Gold is the case in which, under the same broad reference architecture, the destination market is broadly active and reference--activity dependence is strong; because the same measurement records that strong dependence, the near-zero dependence for the currency contracts is not an artefact of the measurement.

The three reference markets share an event clock. A single five-minute bin, 2026-03-23 11:05 UTC, contains the largest reference-price move of the sample for gold and for the euro, and one of the three largest for the yen, at 2.86, 0.76, and 0.68 percent respectively. Simultaneous extreme moves of this kind are a recognized feature of currency and cross-asset markets \citep{barunik2018,lee2020tails,serdengecti2021}. The destination markets nevertheless develop sharply different activity paths and different relations between reference variation and activity. Within one venue and a broadly common reference architecture, similar external linkage coexists with very different destination trading processes.

Finance has long known that linked claims can retain locally formed trading processes. \citet{werner1996} find that British stocks cross-listed in London and New York show intraday patterns resembling matched local peers in each venue, and conclude that order flow is segmented even as information crosses. The fragmentation literature reaches the same conclusion in modern venue structures: trading the same claim in several places changes liquidity commonality and intraday efficiency rather than eliminating venue-specific behavior \citep{klein2021,ligot2021}. Measured integration also depends heavily on the measure used and can overstate how integrated markets are \citep{qin2022}, and formal linkage can coexist with persistent segmentation where implicit barriers remain \citep{li2024barriers}.

A second literature asks why some newly listed derivative contracts attract trading and others do not. \citet{silber1981} and \citet{black1986} relate futures-contract success to the size and volatility of the underlying cash market, to hedging demand, and to competition from existing contracts. The divergence we document --- an active gold contract beside episodic currency contracts on the same venue and architecture --- is a market-development outcome of this kind. The three contracts differ in underlying volatility, fee regime, and scale at once, so we describe the divergence without assigning it to one channel.

Our contribution is direct evidence on how a reference-linked contract's own execution prices behave with and without a live external reference. In conventional linked markets local trading is a constituent of the price link \citep{hasbrouck1995,froot1999,evans2002}, so reference integration and trading-process integration cannot be separated by observation. The same holds for the venue comparisons that dominate recent digital-asset microstructure work: studies of centralized against decentralized exchanges compare venues that each contribute to the price of the asset they trade \citep{barbon2026,chen2024perp,yousaf2023}. Here the separation is institutional. The destination venue trades exposures whose reference prices are formed in mature currency and metals markets that cannot receive its order flow, so the reference layer is delivered by design while the trading process is not. The setting also supplies a within-contract contrast that conventional linked markets lack: the same contract can be observed both while the external price is live and while it is not.

This differs from a conventional price-discovery decomposition, which estimates the relative contributions of two transaction-price venues to a common efficient price \citep{hasbrouck1995}. We instead measure integration directly, as the deviation of destination execution prices from the external reference in open and closed external sessions, and use agreement between external observables and the documented feeds as a data-validity check. The argument keeps three prices apart: the \textbf{external reference price}, formed in mature currency and metals markets; the \textbf{oracle input}, written onchain by a deployer-operated relayer reading those markets\footnote{Hyperliquid, \emph{HIP-3 Deployer Actions}, \url{https://hyperliquid.gitbook.io/hyperliquid-docs/for-developers/api/hip-3-deployer-actions}, retrieved 15 August 2026: deployers submit oracle, mark-input, and external-perpetual price arrays for their markets.}; and the \textbf{destination transaction and mark prices}, set by order matching on the venue's own book. Destination trading does not enter the formation of the external reference price. That condition is institutional, and it does not rule out statistical lead--lag relations between the observed series, since common shocks move both sides; Section 3 states it formally.

The analysis is organized around five questions, defined formally in Section 3: whether the external proxy tracks the documented feeds (H1, a data-validity check); how closely execution prices follow the live reference and how far they move from a stale one (H1$'$); whether reference-price variation and destination activity move together (H2); whether lagged reference tail events add in-sample content for activity beyond the venue's own record (H3); and whether they raise it (H3+). Because the activity questions concern timing, we use an event-history and conditional-intensity representation \citep{hawkes1971,foschi2026}. The evidence begins at each contract's first observable five-minute destination bin, 22 and 23 December 2025.

Table~\ref{tab:hypothesis-status} summarizes the findings. H1 holds. For H1$'$, open-session execution prices sit within a few basis points of the contemporaneous external reference; during closures, deviations from the last available external reference are roughly two to six times larger, last for hours, and are concentrated in a small number of weekends. Over 13 to 17 usable weekends per contract, an exploratory comparison finds that local weekend price moves usually share the sign of the external market's reopening gap. Trading activity develops unevenly: gold becomes broadly active within weeks, while the currency contracts remain episodic. H2 holds for gold only, where excess activity after reference events is positive over the first hour and turns negative over two hours, a short post-event response on an already elevated base. H3 receives only weak in-sample support: lagged reference tail events add small incremental content for all three contracts, significant terms are negative, and gold's short-window term disappears when activity is measured by run onsets. The hazard models are not compared out of sample; the supplementary Hawkes analysis reports held-out likelihood scores (Internet Appendix), which are mixed across blocks and do not establish a forecasting gain. H3$+$ is not supported.

\begin{table}[!htbp]
\centering
\caption{Summary of empirical findings}
\label{tab:hypothesis-status}
\begin{threeparttable}
\small
\begin{tabular}{>{\raggedright\arraybackslash}p{4.6cm}>{\raggedright\arraybackslash}p{3.4cm}>{\raggedright\arraybackslash}p{7.0cm}}
\toprule
Question & Finding & Main evidence \\
\midrule
Does the external reference proxy track the documented feeds? (H1) & Supported; a data-validity check & External observables and documented feeds agree (Table~\ref{tab:layer-contrast}, Panel A). Not evidence of integration. \\
\addlinespace
Do execution prices track the external reference? (H1$'$) & Open sessions: supported. Closed sessions: larger deviations, measured against a stale reference & Open: trade-weighted median absolute premium 2.2--5.4 bp (Table~\ref{tab:execution-premium}, Figure~\ref{fig:exec-premium}) against the contemporaneous external bid. Closed: larger deviations from the last available external reference, persisting for hours. Descriptive; realized oracle updates unobserved. \\
\addlinespace
Do reference-price events and destination activity move together? (H2) & Gold only & Gold: excess activity after reference events positive over the first hour, negative over two hours. Currencies: weak. \\
\addlinespace
Do lagged reference tail events add in-sample information once the destination's own history is known? (H3) & Weak in-sample support for all three contracts; significant terms negative; sensitive to outcome definition & Gold, short window: $-0.093$ ($p=0.011$) from inception, $-0.169$ ($p=0.0002$) in the February sample. Euro and yen, medium window: negative ($p<0.001$; $p=0.025$). Log-likelihood gain from adding reference history, from inception: 5.64, 8.67, 8.66 (yen, euro, gold). Gold run-onset outcome: joint Wald $p=0.61$. In-sample only: the hazard models are not evaluated out of sample, and held-out scores from the supplementary Hawkes analysis are mixed. No forecasting or causal interpretation. \\
\addlinespace
Does that information run from reference to destination with a positive sign? (H3$+$) & Not supported & No robust positive directional evidence. \\
\addlinespace
Do weekend local prices anticipate the reopening? & Exploratory & Local weekend moves and external reopening gaps mostly share sign; local prices end closer to the reopening price for the euro only. \\
\bottomrule
\end{tabular}
\end{threeparttable}
\end{table}

Section 2 gives the institutional setting, Section 3 the framework, and Section 4 data and measurement. Section 5 reports reference alignment and divergent activity paths, and Section 6 the main execution-price evidence. Sections 7 to 9 report the supporting activity and event-dependence analyses, and Section 10 discusses the findings and their limits.

\section{Institutional Setting: Engineered Reference Linkage}\label{institutional-setting}

The three contracts are deployer-deployed perpetual futures under Hyperliquid's HIP-3 framework, listed as \texttt{xyz:JPY}, \texttt{xyz:EUR}, and \texttt{xyz:GOLD}. According to the deployer's documentation, all three are deployed by the same deployer and updated by the same oracle updater, and the documentation describes one pricing methodology for all of them.\footnote{trade.xyz, \emph{XYZ Architecture}, \url{https://docs.trade.xyz/overview/xyz-architecture}; \emph{Perpetual Overview}, \url{https://docs.trade.xyz/perp-mechanics/overview}; \emph{Oracle Price}, \url{https://docs.trade.xyz/perp-mechanics/oracle-price}; \emph{Specification Index}, \url{https://docs.trade.xyz/consolidated-resources/specification-index}; all retrieved 15 August 2026.} Prices are quoted in the conventional orientation of the reference: the yen contract in yen per US dollar (as USD/JPY), so a long position gains when the yen depreciates; the euro contract in US dollars per euro; and the gold contract in US dollars per troy ounce.

Three features of the setting drive the empirical design. The onchain record allows the destination tape to be reconstructed including zero-activity intervals, which matters when trading intensity is treated as an arrival process rather than inferred from active candles. The destination trades continuously while the external currency and metals reference markets keep conventional sessions. And the contract can be tied to those external markets without its own trading entering their price formation. Perpetual futures are continuously traded margined contracts without fixed maturity, held near their reference by a periodic funding payment computed against it, alongside arbitrage and trading activity \citep{he2022perp,ackerer2025}; their dependence on an externally supplied price makes the reference feed a first-order design object \citep{caldarelli2021}. The deployer specifies contract parameters and supplies frequent reference updates. Official documentation separates the oracle input, the mark price, and external price inputs. A relayer computes them and submits updates roughly every three seconds; oracle and mark inputs are clamped to $\pm$50 basis points per update. The product specification links each contract to a Pyth reference page for USD/JPY, EUR/USD, and XAU/USD; the relayer itself is documented as drawing on unnamed institutional liquidity providers and spot markets, so the named feed is a documented reference layer rather than a verified copy of every oracle input.

\textbf{External sessions and the documented fallback.} The external price is used as the oracle price only while the external market is open. For the currency contracts that is Sunday 17:00 to Friday 17:00 New York time; for gold it is Sunday 18:00 to Friday 17:00 New York time, with a daily break from 17:00 to 18:00. Outside those hours, and after any external gap longer than thirty seconds, the documentation describes an internal rule: the oracle follows a continuous-time exponential moving average driven by the difference between the venue's own order-book impact prices and the oracle, while the documented external price stays at its last close. During closures the contract's reference is therefore built from local order-book prices. This is documented design; the realized oracle updates are not observed, so the paper does not verify how the rule operated.

This boundary is what makes the open/closed comparison of Section~\ref{sec:execution} informative. While the external market is open, the venue trades an exposure priced in markets it cannot influence; while it is closed, the reference is formed from the venue's own order book. The three exposures are economically distinct. The yen is a major funding and policy-sensitive currency: interest differentials, carry positioning, global risk allocation, and official-action expectations give its reference movements identifiable financial content, and its reference price is formed continuously in mature currency markets spanning Asian, European, and North American hours. The euro supplies a liquid same-asset-class comparison with a different session profile and ordinary activity path. Gold supplies a global commodity and safe-asset reference whose destination market proves larger and more continuously active.

The destinations also differ in their fee regimes. Official metadata and fee rules place the yen and euro contracts in a reduced-fee growth regime, with trading fees and maker rebates each reduced by at least ninety percent, while gold was ineligible and remained on the standard schedule; the recorded regime metadata date is 19 December 2025, before every observation here.\footnote{Hyperliquid, \emph{Info Endpoint}, \url{https://hyperliquid.gitbook.io/hyperliquid-docs/for-developers/api/info-endpoint}, queried with \texttt{perpDexs} and \texttt{metaAndAssetCtxs} requests on 15 August 2026; Hyperliquid, \emph{Fees}, \url{https://hyperliquid.gitbook.io/hyperliquid-docs/trading/fees}, retrieved 15 August 2026.} Fee structure, and specifically the maker--taker split rather than the total, is known to affect trading rates and liquidity supply \citep{foucault2013,colliard2012,malinova2015}. A common reference architecture thus coexists with different participation economics; the comparison here does not separate the fee regime from the other differences between the contracts.

Several platform-level changes occurred during the sample, but none provides asset-level variation that identifies the lifecycle paths; their dates are listed in the Internet Appendix.

\section{Economic Framework: Engineered Reference Linkage and Locally Formed Trading}\label{economic-framework}

Let \(a\) index the three contracts. The framework is descriptive: it names the economic objects and states the five empirical questions precisely.

\textbf{A latent, asset-specific information environment.} Write \(M_{a,t}\) for the arrival rate of information relevant to exposure \(a\). It is latent and never estimated. It allows reference-price variation and the destination activity state to load on a common asset-specific information environment:

\[
F_{a,t}=f_a\!\left(M_{a,t}\right)+\varepsilon^{F}_{a,t},
\qquad
S^{O}_{a,t}=s_a\!\left(M_{a,t},\,D_a\right)+\varepsilon^{O}_{a,t}.
\tag{1}
\]

\(F_{a,t}\) is the observed reference tail-price process, \(S^{O}_{a,t}\) the destination's current operating condition --- latent, proxied by its own recent activity record --- and \(D_a\) the destination's market design; \(\varepsilon^{F}_{a,t}\) and \(\varepsilon^{O}_{a,t}\) collect the layer-specific variation the information environment does not account for. Equation (1) is notation for a common-factor possibility rather than an estimated model, so no moment condition on the two components is imposed. The maps \(f_a\) and \(s_a\) are unrestricted and asset-specific: the contracts differ in information environments as well as designs, so cross-contract differences cannot be attributed to \(D_a\). The structure is that of the volume--volatility literature, in which price variability and trading activity covary positively because both load on the unobserved number of within-day information arrivals, the relation vanishing when that variable has no variance \citep{clark1973,tauchen1983}. What we borrow is the possibility that two markets move together because both reflect the same information flow, with no channel between them.

\textbf{Destination arrival intensity.} With \(N^{O}_a\) and \(N^{F}_a\) the destination and reference counting processes,

\[
\lambda^{O}_{a}(t)=\mu_{a}\!\left(Z_{a,t},D_a\right)
+H^{O}_{a}\!\left(\mathcal{H}^{O}_{a,t^-}\right)
+H^{F}_{a}\!\left(\mathcal{H}^{F}_{a,t^-}\right),
\tag{2}
\]

where \(\lambda^{O}_{a}\) is the conditional intensity of \(N^{O}_a\); \(\mu_a\) is a baseline depending only on observed states and design; \(H^{O}_a\) and \(H^{F}_a\) map the strictly lagged histories \(\mathcal{H}^{O}_{a,t^-}\) and \(\mathcal{H}^{F}_{a,t^-}\) into intensity contributions; and \(Z_{a,t}\) collects observed conditioning states --- calendar month and the lagged one-hour reference-volatility state. Same-bin reference events are excluded from \(\mathcal{H}^{F}\) throughout, because a five-minute lattice cannot order contemporaneous events. Equation (2) decomposes measured intensity, not trader motives.

\textbf{The architecture.} The load-bearing condition applies to the external reference price alone:

\[
\textbf{(NF)}\qquad \text{destination trading does not enter the formation of } P^{\mathrm{ext}}_{a,t}.
\tag{3}
\]

(NF) is an institutional condition, evidenced by the architecture rather than by our estimates. It separates the reference from destination trading in measurement; it does not by itself imply H2, H3, or H3+.

Market age is used only as a descriptive index in Section 5 and enters no specification.

\textbf{The five empirical objects.}

\textbf{H1 --- Reference-layer alignment.} The external reference proxy closely tracks the documented feed layer associated with the contract. The testable object is agreement between two observable series; that those feeds enter the contract's reference architecture is documentation. Because two providers quoting the same external price agree almost by construction, H1 is a data-validity check, not evidence of integration.

\textbf{H1$'$ --- Execution-price alignment.} Let \(P^{\mathrm{exec}}_{a,i}\) be the price of destination trade \(i\) and \(P^{\mathrm{ext}}_{a,t(i)}\) the external reference price available at that time. The execution premium is
\[
\pi_{a,i}=10^{4}\left(P^{\mathrm{exec}}_{a,i}/P^{\mathrm{ext}}_{a,t(i)}-1\right)\ \text{basis points}.
\tag{1$'$}
\]
H1$'$ states that \(\pi\) is small while the external market is open, measured against a contemporaneous quote. When the external market is closed, \(P^{\mathrm{ext}}\) is the last pre-closure price, a stale benchmark that the external market will itself revise at reopening, and nothing in the architecture constrains \(\pi\) to stay small. The closed-session statistic therefore measures deviation from a stale reference; it is a different comparison, not a second test of the same alignment.

\textbf{H2 --- Reference-price variation / destination-activity dependence.} External reference-price variation and destination trading activity exhibit economically meaningful dependence. H2 is defined without reference to shape; the realized geometry is used in Section~\ref{reference-price-variation-and-gold-destination-activity} to interpret it.

\textbf{H3 --- Incremental in-sample predictive content of strictly lagged reference tail events.} Because the conditioning state \(Z\) already contains lagged reference volatility, H3 asks whether reference \emph{tail events} carry information beyond recent volatility and the destination's own record, not whether reference history matters in general. \[
\lambda^{O}_{a}\!\left(t \mid Z,\mathcal{H}^{O},\mathcal{H}^{F}\right)
\;\neq\;
\lambda^{O}_{a}\!\left(t \mid Z,\mathcal{H}^{O}\right).
\tag{4}
\] H3 concerns in-sample conditional dependence, not out-of-sample forecasting performance, causal information transmission, or sign.

\textbf{H3+ --- Positive directional participation propagation.} \[
\lambda^{O}_{a}\!\left(t \mid Z,\mathcal{H}^{O},\mathcal{H}^{F}\right)
\;>\;
\lambda^{O}_{a}\!\left(t \mid Z,\mathcal{H}^{O}\right),
\tag{5}
\] robustly and with direction-specific timing evidence.

\textbf{H1 does not imply H2. H2 does not imply H3. H3 does not imply H3+.} Close reference-layer alignment can coexist with little destination trading; two processes can reflect a common information environment without either one's event record informing the other's arrivals; and reference history can be conditionally informative without that information taking a positive directional form. The rest of the paper uses these three terms --- co-movement (H2), incremental in-sample content (H3), and positive directional propagation (H3+) --- in exactly these senses.

H3 asks whether the destination's intensity depends on the reference history once its own history is known --- the property \citet{didelez2008} formalizes as local independence for marked point processes. Section~\ref{reference-information-conditional-on-the-local-record} explains why local independence is not reported as a finding.

\textbf{An economic reading.} The objects map onto three familiar questions. \emph{Price formation:} where is the destination's price set --- by the imported reference or by local trading? \emph{Supply of the reference:} the external market supplies a live price only during its session, so the open/closed contrast changes what the oracle can import. \emph{Demand and participation:} destination traders keep trading when that supply stops, so locally formed trading is observable precisely when the reference is stale.

\begin{figure}[!htbp]
\centering
\begin{tikzpicture}
\node[anchor=south west,inner sep=0] (img) at (0,0) {\includegraphics[width=0.98\textwidth]{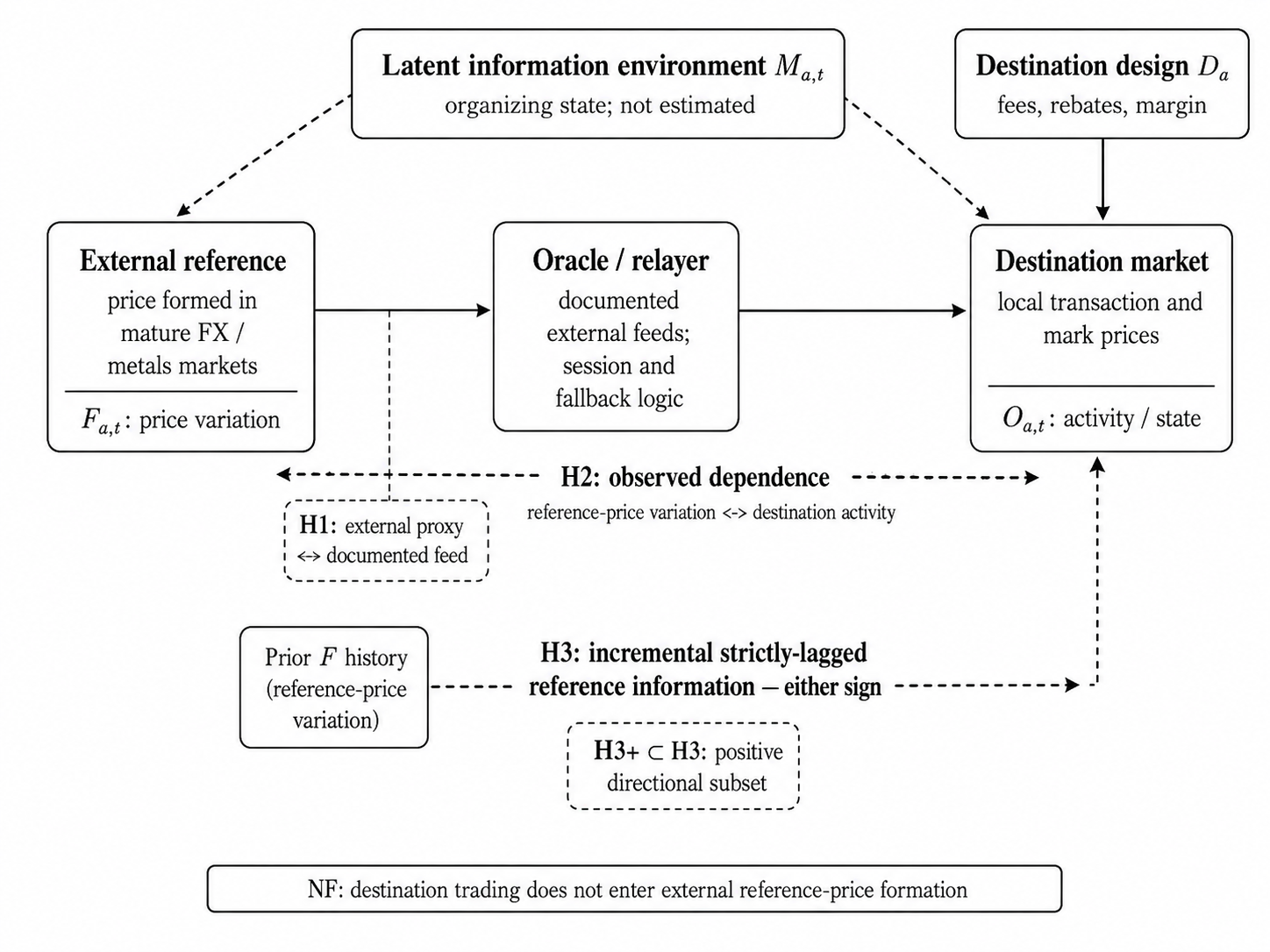}};
\begin{scope}[x={(img.south east)},y={(img.north west)}]
  \fill[white] (0.3377,0.2587) rectangle (0.8626,0.3370);
  \node[anchor=west,font=\bfseries\fontsize{10.5}{12.5}\selectfont] at (0.345,0.3130) {H3: incremental predictive content of};
  \draw[densely dashed,line width=0.8pt] (0.3377,0.2772) -- (0.415,0.2772);
  \node[anchor=west,font=\bfseries\fontsize{10.5}{12.5}\selectfont] at (0.415,0.2772) {lagged reference history --- either sign};
  \draw[densely dashed,line width=0.8pt,-{Stealth[length=2.6mm]}] (0.805,0.2772) -- (0.8626,0.2772);
\end{scope}
\end{tikzpicture}
\caption{\textbf{Institutional and empirical architecture.} Solid arrows denote institutional channels; dashed relations denote latent or tested dependence. NF is an institutional separation condition that permits the reference and destination layers to be measured separately; it is not a causal-identification assumption. H3+ is the positive directional subset of H3.}
\label{fig:architecture}
\end{figure}

Figure~\ref{fig:architecture} places the three prices, the empirical objects, and the non-feedback condition in one diagram.

\section{Data and Measurement}\label{data-and-measurement}

\textbf{The destination tape.} We reconstruct a complete five-minute destination tape from onchain fill records. In the reconciliation window used to validate it (1 February to 13 August 2026, which extends beyond the estimation samples), the tape contains 8.05 million distinct trades across 167,031 expected five-minute bins, with no bin unobserved, and restores 36,244 zero-activity bins omitted by the alternative candle source. The estimation samples are subsets of the reconstructed record and are defined below; Internet Appendix Table~IA.1 reconciles every count reported in the paper to its sample and denominator. Zero-activity exposure is the denominator of a tail-arrival study: the estimand is the arrival rate of extreme destination activity, so quiet periods enter directly through the integrated intensity, and the intermittency of the currency destinations is itself a finding of Section 5. The reconstruction reproduces every previously defined tail-event timestamp at each threshold. Fill semantics, the de-duplication rule yielding distinct trades from two-sided fill records, provenance hashes, and the reconciliation are in the Internet Appendix.

Destination trading is observed at the individual transaction, as in recent transaction-level studies of digital-asset markets \citep{gemayel2024}. Two measurement facts govern what the destination variable is. Position-transition fields in the fill schema are not aggressor-side flags, so we construct no signed order-flow series; and the schema contains no open interest, funding, liquidation flag, order-book depth, or quote series. Destination activity is trading intensity, not liquidity, depth, capital, or informed flow.

\textbf{Reference series and events.} The destination venue trades continuously while the reference markets observe conventional session hours. Evidence from conventional venues indicates that changes to trading-hours structure alter intraday volatility \citep{frommel2023}, though that evidence concerns hours extensions in a single currency pair rather than continuous trading. Reference prices are Dukascopy minute bid closes aggregated to UTC five-minute left-closed bars; the reference observable is the absolute simple return in basis points, with returns immediately following a gap excluded. A reference event (F) occurs when that observable meets its threshold, a destination event (O) when the five-minute count of distinct trades meets its own. Timestamps are bar left edges, so same-bin events are contemporaneous and cannot be ordered; same-bin F is excluded from every directional regressor and from all pre-jump event history.

\textbf{Samples.} The activity analyses use two samples with the same endpoint, 30 July 2026 00:00 UTC exclusive, which falls before the yen episode described in the Introduction. The primary \emph{inception sample} begins at each contract's first complete observable five-minute destination bin (22 December 2025 for gold, 23 December for the two currency contracts; 188,950 observable bins in total). The \emph{February sample} begins on 1 February 2026 (154,651 bins) and covers about 82 percent of each contract's observable market life; it is the sample of the earlier analysis and is kept as the benchmark. The extension restores the first 18 percent of each contract's observable life; every early bin is retained, and no active start or active regime is chosen after observing the data. Table~\ref{tab:reading-guide} summarizes the samples and the terms used in the results; exact start timestamps are in Table~\ref{tab:formation} and bin counts in Tables~\ref{tab:layer-contrast} and \ref{tab:formation}, and every count is reconciled in Internet Appendix Table~IA.1.

\begin{table}[!htbp]
\centering
\caption{Reading guide: samples and terms used in the results}
\label{tab:reading-guide}
\small
\begin{tabular}{p{4.1cm}p{11.4cm}}
\toprule
\multicolumn{2}{l}{\textit{Panel A. Samples}}\\
Inception sample (primary) & First complete observable destination bin (22--23 December 2025) to 30 July 2026. Primary sample for the activity analyses of Sections 5 and 7--9. Thresholds are estimated on its first 40 percent. \\
February sample (benchmark) & 1 February to 30 July 2026, same endpoint. The sample of the earlier analysis, reported alongside the primary sample. \\
Inception sample, February thresholds & The inception sample with the February sample's thresholds; a check on threshold scale only. \\
Execution sample & Every distinct trade from 1 February to 30 July 2026 with a valid reference: in open sessions and transitions, the latest completed external minute bar, closed less than 60 seconds before the trade; during closures, the last bar completed before the closure began, which may be much older (Section~\ref{sec:execution}). \\
\addlinespace
\multicolumn{2}{l}{\textit{Panel B. Terms}}\\
Reference tail event (F) & A five-minute bin whose absolute external return meets its q95 threshold, the 95th percentile on the first 40 percent of the sample. \\
Destination event (O) & A five-minute bin whose count of distinct trades meets its own q95 threshold. \\
Premium & Execution price's distance from the external bid, in basis points. \\
Short and medium windows & Reference tail events in the previous 5--60 and 65--240 minutes. \\
Activity hazard & Section 8's model: for each five-minute bin, the probability of a destination event given the lagged covariates (complementary log-log link). A negative coefficient means the covariate is associated with a lower event probability. \\
Run onset & The first bin of a run of consecutive destination-event bins; the alternative outcome in Section 8. \\
C0, D0, D1, D2 & Conditioning sets of the activity hazard in Section 8. C0: calendar month and reference history. D0: C0 plus lagged one-hour reference volatility. D2: D0 plus the destination's own activity history. D1: D2 without reference tail-event history. \\
$\Delta$LL & Increase in the in-sample log-likelihood when terms are added; larger is a better in-sample fit. No out-of-sample or joint cluster-robust test of these gains is reported. \\
Cross term $K_{O\leftarrow F}$ & In the Hawkes summary (Sections 7 and 9), the fitted model's expected number of additional destination events following one reference tail event. A summary of ordered event histories, not a transmission effect. \\
\bottomrule
\end{tabular}
\end{table}

\textbf{Thresholds.} Thresholds are global percentiles estimated on the first 40 percent of each panel, per stream, and never re-estimated by month or session. They, the lag windows, and the diagnostics were fixed between 13 and 15 August 2026, after the February-sample analysis and before submission; there is no externally registered analysis plan. Recalibrating on the longer panel materially changes event density, especially for the currency contracts, so the February thresholds are also applied to the longer panel as a separate diagnostic treatment. Gold's classification is unchanged under that treatment on every reported object; recalibration raises event density and descriptive magnitude, and all three treatments are tabulated in the Internet Appendix.

\textbf{Execution prices.} The execution-price analysis in Section~\ref{sec:execution} uses the individual onchain fills. Each trade appears as two fill records (maker and taker) sharing a trade identifier and price; we keep one record per identifier, giving 1,348,955, 1,360,344, and 4,654,445 distinct yen, euro, and gold trades between 1 February and 30 July 2026. Timestamps are block times in UTC milliseconds; trades in the same block share a timestamp, and we use no ordering within a block. This sample begins on 1 February because the processed minute reference series begin then. Each trade is matched to the close of the latest completed Dukascopy minute bar if that bar closed less than 60 seconds before the trade; there is no interpolation or forward filling, and widening the tolerance to 15 minutes changes the matched share by less than one percentage point. During a closure the reference is the close of the last bar completed before the closure began. Figure~\ref{fig:motivation} uses one-second mid quotes from a different source and enters no estimate. Because the reference is the bid quote, every measured premium contains roughly half the external bid--ask spread, which is not observed; the premium is therefore not a pure basis. Dukascopy minute bars are sometimes missing in documented open hours --- most visibly for gold in March 2026, affecting 7 percent of gold's documented-open trades (6 percent of all gold trades), and on US holidays --- and those trades are reported separately and excluded from the open-session statistics. Session rules, holiday and data-gap detection, alignment diagnostics, and the bootstrap are documented in the Internet Appendix.

\textbf{Use of AI-assisted tools.} During the preparation of this work the author used Claude Opus 5.5 (Anthropic) to assist with analysis code, consistency checks of reported numbers, and language editing and review of the text. After using this tool, the author reviewed and edited the content as needed and takes full responsibility for the content of the published article.

\section{Engineered Reference Alignment, Divergent Trading Paths}\label{closely-aligned-reference-inputs-different-paths-of-destination-trading-process-formation}

Under one broad oracle-linked reference architecture, the external reference proxy tracks each contract's documented feed layer closely and to a similar degree, while destination activity develops along different paths and at different speeds. A listed contract need not become an active market.

\begin{figure}[!htbp]
\centering
\includegraphics[width=120mm]{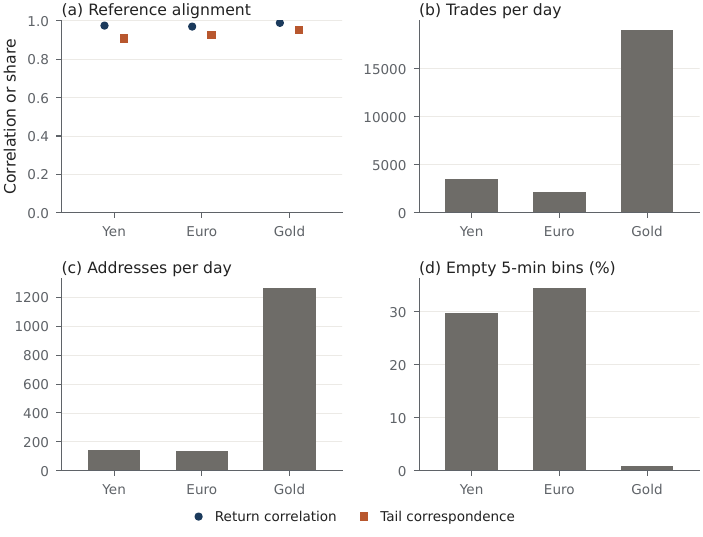}
\caption{\textbf{Reference layer versus destination layer.} (a) Alignment of the external reference proxy with the documented feeds, inception sample: correlation of signed five-minute returns (circles) and same-or-next-bin tail correspondence (squares), on a common zero-to-one scale. (b)--(d) Destination activity, February sample: median daily distinct trades, median daily active trading addresses, and the share of five-minute bins with no trade. Addresses are not economic persons. Values are those of Table~\ref{tab:layer-contrast}.}
\label{fig:layer-contrast}
\end{figure}

\begin{table}[!htbp]
\centering
\caption{Reference layer and destination layer}
\label{tab:layer-contrast}
\begin{threeparttable}
\small
\begin{tabular}{lrrr}
\toprule
Metric & JPY & EUR & GOLD \\
\midrule
\multicolumn{4}{l}{\textit{Panel A. Reference layer: observable-inception alignment audit}}\\
Signed five-minute return correlation & 0.9754 & 0.9704 & 0.9896 \\
Aligned return pairs & 44,115 & 43,397 & 39,266 \\
Median absolute return difference (bp) & 0.1237 & 0.0876 & 0.3980 \\
Highest-correlation lag (minutes) & 0 & 0 & 0 \\
Same-or-next-bin tail correspondence & 90.82\% & 92.49\% & 95.26\% \\
Median matched tail lag (minutes) & 0 & 0 & 0 \\
Median tail magnitude: external / feed (bp) & 7.16 / 6.95 & 6.07 / 5.94 & 33.81 / 33.51 \\
Inception-native q95 F threshold (bp) & 5.5534 & 4.7388 & 24.8365 \\
F events & 1,580 & 1,957 & 1,605 \\
February correlation / tail benchmark & 0.9803 / 89.72\% & 0.9676 / 90.69\% & 0.9886 / 94.43\% \\
\addlinespace
\multicolumn{4}{l}{\textit{Panel B. Destination layer: February benchmark}}\\
Median daily distinct trades & 3,548 & 2,158 & 19,027 \\
Median daily notional & 3,205,607 & 2,877,786 & 42,834,880 \\
Median daily active addresses & 146 & 137 & 1,264 \\
Median five-minute distinct trades & 6 & 3 & 48 \\
Zero-trade five-minute share & 29.72\% & 34.47\% & 0.91\% \\
Share of O events in multi-bar runs & 89.31\% & 84.96\% & 69.06\% \\
q95 O threshold (trades) & 250 & 286 & 439 \\
O events & 1,094 & 931 & 1,338 \\
Observable five-minute bins & 51,548 & 51,551 & 51,552 \\
\addlinespace
\multicolumn{4}{l}{\textit{Panel C. Institutional participation environment}}\\
Fee mode & Growth & Growth & Standard \\
\bottomrule
\end{tabular}
\begin{tablenotes}[flushleft]\footnotesize
\item Notes: Panels use different samples: Panel A the inception panel, Panel B the February panel (Internet Appendix Table IA.1). Panel A extends the unchanged alignment procedure to each observable-inception start. Tail correspondence is the fraction of inception-native external q95 anchors with a documented-feed move above the same magnitude threshold in the same or next bin. The final Panel A row reports the February-window audit replication. Destination notional is in each contract's canonical fill units and is not a common dollar-risk measure. Addresses are trading addresses, not economic persons. Growth mode reduces trading fees and maker rebates by at least 90 percent; GOLD is ineligible. No design effect is estimated.
\end{tablenotes}
\end{threeparttable}
\end{table}

\subsection{The reference layer}\label{the-reference-layer}

\textbf{Finding.} The external reference proxy tracks each contract's documented feed closely and to a similar degree (Figure~\ref{fig:layer-contrast}, panel a). From observable inception, signed five-minute external returns track the documented reference feeds at correlations of 0.9754, 0.9704, and 0.9896, with median absolute differences of 0.1237, 0.0876, and 0.3980 basis points. The correlation peak and median matched tail lag are zero for every contract, and at the inception-native external tail anchors 90.82, 92.49, and 95.26 percent have a feed move above the same magnitude threshold in the same or next bin (Table~\ref{tab:layer-contrast}). The February window gives the same conclusions (final row of Table~\ref{tab:layer-contrast}, Panel A). The external series is therefore a valid proxy for the documented feed; it is not a record of the realized onchain oracle. How closely the destination's own prices follow it is the subject of Section~\ref{sec:execution}.

\subsection{The destination layer}\label{the-destination-layer}

\textbf{Finding.} The destination processes, by contrast, are not comparable across contracts (Figure~\ref{fig:layer-contrast}, panels b--d). In the February sample, median daily distinct trades are 19,027 for gold against 3,548 for the yen and 2,158 for the euro; median daily active addresses are 1,264 against 146 and 137; and only 0.91 percent of gold's five-minute bins are empty, against 29.72 and 34.47 percent. Notional, median five-minute trades, and run structure order the contracts the same way (Table~\ref{tab:layer-contrast}).

\begin{figure}[!htbp]
\centering
\includegraphics[width=\textwidth]{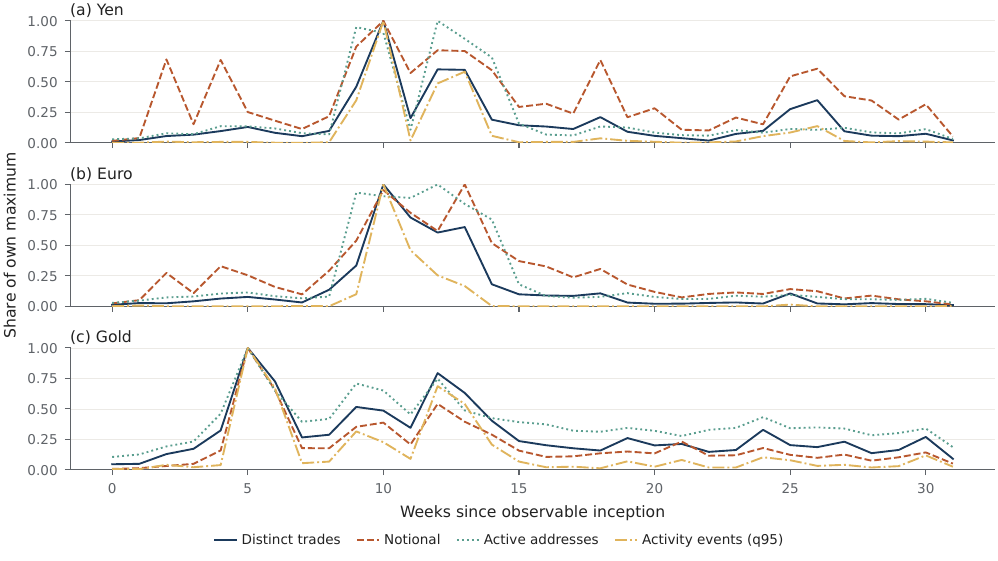}
\caption{\textbf{Destination activity by market age.} Weekly totals by weeks since each contract's observable inception: distinct trades, notional, active trading addresses, and destination activity events (q95). Each series is divided by its own within-contract maximum, so the figure compares lifecycle shape, not activity levels; levels are in Figure~\ref{fig:layer-contrast} and Table~\ref{tab:formation}. The full recovered sample is shown; no active window or break is selected.}
\label{fig:lifecycle}
\end{figure}

The inception histories separate market existence from an economically active destination trading process. Over their first partial December the yen and euro contracts trade on nine active days each, recording 4,002 and 8,870 distinct trades but leaving 79.44 and 70.94 percent of five-minute bins empty and generating one and five native destination events. Gold over its first ten active days records 35,437 trades with a 22.75 percent empty-bin share, and by January reaches 807,863 trades and 16,104 active addresses with a 5.00 percent empty-bin share and 355 native events; its activity is broad and continuous from that point onward. The currency contracts expand gradually through January and February, and their activity then expands sharply in a single March episode, when empty-bin shares fall to 8.73 and 5.62 percent. Figure~\ref{fig:lifecycle} shows the weekly paths by market age; Table~\ref{tab:formation} reports compact December, January, and March snapshots. The complete calendar record is in the Internet Appendix.

March is compositionally unusual for the two currency contracts: trades are smaller and less dispersed, activity is less concentrated across addresses, and the activity level largely recedes in April. More than half of March addresses remain active in April, so the episode is not simply a participant set that appears and disappears. Gold shows no comparable discontinuity. We describe March as an episodic activity expansion. The yen contract's largest destination activity episode is visible in the destination record without a comparably large reference-history relation accompanying it.\footnote{The full composition diagnostic is in the Internet Appendix. No points, airdrop, liquidity-mining, competition, or subsidy program for these contracts was identified in the reviewed official sources, which is a bounded negative finding rather than proof of absence.}

\begin{table}[!htbp]
\centering
\caption{Sample coverage and destination-activity snapshots}
\label{tab:formation}
\begin{threeparttable}
\small
\begin{tabular}{llrrr}
\toprule
\multicolumn{5}{l}{\textit{Panel A. Sample coverage}}\\
\addlinespace
Asset & & Observable start (UTC) & Observable bins & February share (\%) \\
\midrule
JPY  & & 23 Dec 2025, 15:00 & 62,892 & 81.96 \\
EUR  & & 23 Dec 2025, 16:25 & 62,875 & 81.99 \\
GOLD & & 22 Dec 2025, 14:45 & 63,183 & 81.59 \\
\midrule
\multicolumn{5}{l}{\textit{Panel B. Destination-activity snapshots}}\\
\addlinespace
Asset & Period & Distinct trades (thousands) & Active addresses & Zero-trade bins (\%) \\
\midrule
JPY  & December (partial) & 4.0     & 228    & 79.4 \\
     & January            & 85.0    & 1,708  & 43.0 \\
     & March              & 700.5   & 7,416  & 8.7 \\
\addlinespace
EUR  & December (partial) & 8.9     & 220    & 70.9 \\
     & January            & 60.7    & 1,612  & 43.8 \\
     & March              & 973.5   & 7,607  & 5.6 \\
\addlinespace
GOLD & December (partial) & 35.4    & 1,780  & 22.8 \\
     & January            & 807.9   & 16,104 & 5.0 \\
     & March              & 1,455.4 & 21,229 & 0.03 \\
\bottomrule
\end{tabular}
\begin{tablenotes}[flushleft]\footnotesize
\item Notes: The endpoint is 30 July 2026 00:00 UTC exclusive. February share is the benchmark's share of recovered observable life. Panel B shows three selected months, not a complete monthly sample; zero-trade bins are the share of five-minute bins without a trade. Addresses are not economic persons. Exact first-fill timestamps and the complete monthly record, including February, April to July, notional, active days, and native q95 event counts, are in the Internet Appendix. Partial December is retained; March is not defined as a regime or break.
\end{tablenotes}
\end{threeparttable}
\end{table}

\subsection{A standardized reference and a locally formed market}\label{economic-interpretation}

All three contracts existed and traded from the same December days under the same reference architecture, and their reference layers align to a similar standard. What differs is the path each destination activity process took afterwards: broad and continuous for gold within weeks, episodic for the two currency contracts. For the yen this is the first substantive result: its reference layer is as closely aligned with its documented feed as the others, and the local trading process around it nonetheless remains intermittent. The reference-linkage architecture is the standardized component; the destination activity process is locally formed. The comparison echoes the cross-listing evidence of \citet{werner1996}, with a different institutional mechanism: their segmentation is associated with market-switching frictions, whereas destination trading here does not enter external reference-price formation.

The contracts differ simultaneously in exposure, asset class, scale, age, and fee regime, so the divergence is not attributed to design or to market age, and no month is treated as a regime or break. The external series measures the documented reference feeds; the realized oracle tape is not observed. Secondary cautions are in the Internet Appendix.

\section{Execution Prices and the External Reference}\label{sec:execution}

\begin{figure}[!htbp]
\centering
\includegraphics[width=\textwidth]{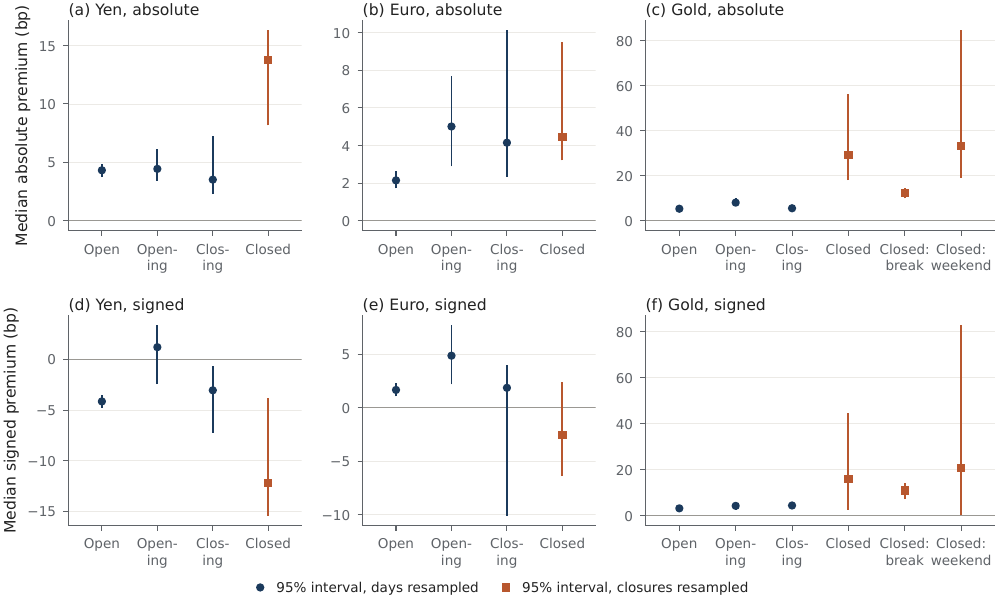}
\caption{\textbf{Execution premium over the external reference, by external session.} Points are trade-weighted medians of the premium over the Dukascopy bid, in basis points; vertical lines are 95 percent bootstrap intervals. Top row: median absolute premium. Bottom row: median signed premium. Open-session and transition values (circles) are measured against the live quote, and their intervals resample UTC days. Closed-session values (squares) are deviations from the last pre-closure quote, which is stale, and their intervals resample whole closures. ``Opening'' and ``Closing'' are the thirty-minute transitions. Gold's closed-session total is also split into one-hour daily breaks and weekends with a fresh pre-closure reference. Vertical scales differ across contracts. Realized oracle updates are not observed. Values are those of Table~\ref{tab:execution-premium}. 1 February to 30 July 2026.}
\label{fig:exec-premium}
\end{figure}

While the external market is open, execution prices sit within a few basis points of the contemporaneous external quote. During closures, trading continues and execution prices move away from the last external quote, by roughly two to six times as much and for hours. Figure~\ref{fig:exec-premium} shows both results; Table~\ref{tab:execution-premium} gives the numbers. The two comparisons are not the same kind of object: the open-session benchmark is a live quote, whereas the closed-session benchmark is a stale quote that the external market itself will revise when it reopens.

\subsection{Measurement}

\textbf{The premium.} For every distinct trade between 1 February and 30 July 2026, the premium \(\pi\) in equation (1$'$) is the execution price's distance from the external bid, in basis points (Section~\ref{data-and-measurement}). A median absolute premium of 4 basis points means that half of all trades executed within 0.04 percent of the reference.

\textbf{Sessions.} Sessions follow the documented external hours in New York time (Section~\ref{institutional-setting}), so the US daylight-saving change on 8 March is handled. The thirty minutes after each reopening and before each close are reported separately as transitions. Open and closed statistics are never pooled, because the reference means different things in the two states: a live price when open, and the last pre-closure price when closed.

\textbf{Uncertainty.} Intervals are 95 percent bootstrap intervals (999 draws). For open sessions and transitions the bootstrap resamples whole UTC calendar days, which preserves all dependence within a day. A weekend closure spans about three calendar days and every trade in it shares one pre-closure reference, so for closed sessions the bootstrap resamples whole closures instead: 25 weekends for the yen and the euro, and for gold 25 weekends and 103 daily breaks, each resampled within its own group. The number of days or closures, not the number of trades, is the effective sample size.

\begin{table}[!htbp]
\centering
\caption{Execution premium over the external reference, by external session}
\label{tab:execution-premium}
\begin{threeparttable}
\small
\setlength{\tabcolsep}{3pt}
\begin{tabular}{llrrrr}
\toprule
Contract & Session & Trades$^{a}$ & Days & Median signed & Median absolute \\
\midrule
Yen & Open & 972,251 & 154 & $-4.15$ [$-4.77$, $-3.53$] & 4.33 [3.75, 4.89] \\
 & Opening transition & 3,354 & 25 & $+1.21$ [$-2.45$, $+3.37$] & 4.45 [3.43, 6.17] \\
 & Closing transition & 1,075 & 25 & $-3.05$ [$-7.23$, $-0.63$] & 3.53 [2.29, 7.29] \\
 & Closed & 361,814 & 75 & $-12.23$ [$-15.45$, $-3.85$] & 13.73 [8.17, 16.29] \\
\addlinespace
Euro & Open & 1,034,940 & 152 & $+1.65$ [$+1.05$, $+2.29$] & 2.15 [1.73, 2.67] \\
 & Opening transition & 3,781 & 25 & $+4.85$ [$+2.17$, $+7.69$] & 5.01 [2.89, 7.71] \\
 & Closing transition & 1,539 & 25 & $+1.85$ [$-10.11$, $+3.99$] & 4.15 [2.35, 10.11] \\
 & Closed & 316,326 & 75 & $-2.53$ [$-6.39$, $+2.37$] & 4.47 [3.21, 9.47] \\
\addlinespace
Gold & Open & 3,454,990 & 146 & $+3.25$ [$+2.37$, $+4.01$] & 5.41 [4.89, 5.99] \\
 & Opening transition & 123,448 & 113 & $+4.33$ [$+2.73$, $+6.09$] & 8.11 [6.69, 9.97] \\
 & Closing transition & 48,301 & 116 & $+4.49$ [$+3.25$, $+5.63$] & 5.61 [4.87, 6.37] \\
 & Closed: all closures & 681,985 & 178 & $+15.97$ [$+2.69$, $+44.83$] & 29.29 [18.08, 56.49] \\
 & \quad fresh ref.: daily break & 75,113 & 96 & $+10.97$ [$+7.3$, $+14.2$] & 12.25 [10.0, 14.8] \\
 & \quad fresh ref.: weekends & 543,365 & 63 & $+20.71$ [$+0.2$, $+82.8$] & 33.29 [19.1, 84.5] \\
\bottomrule
\end{tabular}
\begin{tablenotes}[flushleft]\footnotesize
\item Notes: $^{a}$Trades with a reference price. Premium $=10^{4}(P^{\mathrm{exec}}/P^{\mathrm{ext}}-1)$ in basis points, one observation per distinct trade, 1 February to 30 July 2026. The reference is the Dukascopy minute bid: during open sessions and transitions, the close of the latest completed bar (at most 60 seconds old); during closures, the close of the last bar before the closure. Measuring against the bid adds roughly half the external spread to every premium. Brackets are 95 percent bootstrap intervals (999 draws). Open and transition rows resample UTC calendar days. Closed rows resample whole closures, because a weekend closure spans about three calendar days and all its trades share one pre-closure reference: 25 weekends for the yen and the euro; for gold, 25 weekends and 103 daily breaks resampled separately (indented rows: 96 breaks and 21 weekends). Calendar-day intervals for the closed rows are in Internet Appendix Table IA.4; the 90th and 95th percentiles of the absolute premium are in Internet Appendix Table IA.25. Days is the number of days with referenced trades in the cell; it is not the number of independent closures. Transitions are the 30 minutes after a reopening and before a close. All statistics are trade-weighted; they are not weekend-level or typical-episode statistics (Section~\ref{sec:execution}). Gold's two indented rows split the 618,478 closed-session trades whose last pre-closure reference is at most one hour old (closures of at most two hours are daily breaks, longer ones weekends). The yen and euro closed rows include all closures. Trades without a reference are excluded; the full accounting, which reconciles exactly to each contract's 1,348,955, 1,360,344, and 4,654,445 trades, is Internet Appendix Table IA.6.
\end{tablenotes}
\end{threeparttable}
\end{table}

\subsection{Open sessions: close alignment with small persistent offsets}

\textbf{Finding.} While the external market is open, half of all trades execute within 2.2 to 5.4 basis points of the external quote. The median absolute premium is 2.15 basis points for the euro, 4.33 for the yen, and 5.41 for gold, with intervals of roughly $\pm$0.5 basis points over 146 to 154 trading days. Ninety percent of trades lie within 5.0, 8.2, and 16.4 basis points respectively. Weighting each minute equally instead of each trade gives nearly the same medians (2.60, 4.25, and 4.36), so bursts of high-frequency trading do not drive the result.

\textbf{Offsets.} Each contract also carries a small, persistent offset. The median signed premium is $-4.15$ basis points for the yen, $+1.65$ for the euro, and $+3.25$ for gold, and every interval excludes zero (Figure~\ref{fig:exec-premium}, bottom row). The offsets are level differences rather than noise: for the currencies, the minute-level autocorrelation of the premium is still about 0.5 after an hour, and gold's offset mean-reverts fastest (0.42 at one minute and 0.17 at one hour; Internet Appendix Figure~IA.5).

\textbf{Qualification.} The source of the offsets cannot be pinned down. Measuring against the bid adds about half the external spread to every premium, and the venue's oracle draws on providers other than our reference series; funding, contract design, and quote differences could each contribute.

\subsection{Closed sessions: deviation from a stale reference}

\begin{figure}[!htbp]
\centering
\includegraphics[width=\textwidth]{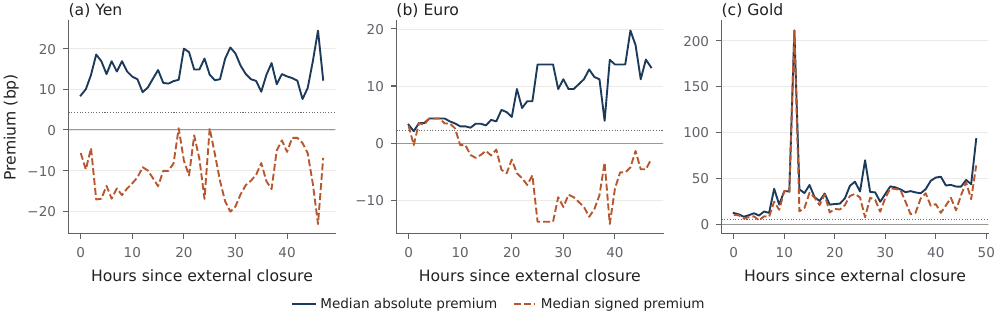}
\caption{\textbf{Closed sessions: deviation from the last pre-closure quote.} Median absolute (solid) and median signed (dashed) premium of trades against the last external quote before the closure, by hours since the closure, in basis points. Hour bins with fewer than 200 trades are omitted. The dotted line is the contract's open-session median absolute premium. Vertical scales differ across contracts. 1 February to 30 July 2026.}
\label{fig:closed-drift}
\end{figure}

\textbf{Finding.} When the external market closes, execution prices move away from the last external quote. Trade-weighted median absolute premiums rise to 13.7 basis points for the yen (3.2 times the open-session level), 4.5 for the euro (2.1 times), 12.3 for gold's daily one-hour break (2.3 times), and 33.3 for gold weekends (6.2 times). Figure~\ref{fig:closed-drift} shows that the deviation persists through the closure rather than closing quickly.

\textbf{Trade-weighted, not weekend-weighted.} The closed-session statistics count each trade once, so a heavily traded weekend carries more weight than a quiet one. They describe the deviations that trades faced, not the outcome of a typical weekend, and weekend outcomes vary widely. Summarizing each weekend closure by its median signed premium (25 per contract, all closures longer than two hours), the 10th and 90th percentiles across weekends are $-21$ and $+65$ basis points for gold. The centre of that weekend-level distribution ($+3.8$, $-5.9$, and $+1.9$ basis points for gold, the yen, and the euro) shows that weekend deviations do not share a common sign; it is not a measure of their typical size. The most heavily traded weekend is gold's of 27 February to 1 March 2026, with a median deviation of $+163$ basis points over about 123,000 trades. It is retained in every statistic, and the Internet Appendix reports the weekend-level reopening comparison with and without it.

\textbf{Qualifications.} The result does not depend on stale anchors: closures whose last pre-closure reference is more than an hour old, all caused by gaps in the reference data, can be excluded without changing the conclusions (Internet Appendix). Closed-session persistence is not comparable with open-session persistence. Minute-level autocorrelations of the closed-session premium stay between 0.7 and 1.0 for an hour, but with the reference fixed the premium is a rescaled execution-price level, and a price level is persistent almost by construction; the open-session autocorrelation measures the persistence of a basis against a moving reference. Opening transitions have the widest tails relative to their medians (95th percentiles of 18.6, 22.9, and 59.3 basis points; Internet Appendix Table~IA.25), consistent with execution prices realigning as the external market reopens; these samples are small, at 25 to 129 episodes.

\subsection{Interpretation}

While the external market is open, execution prices stay within a few basis points of the contemporaneous quote, as the engineered link is designed to deliver. The external quote, the oracle providers, and the venue's traders also respond to the same market, so this alignment is consistent with the link operating as documented but cannot be separated from common information. When the reference stops updating, the destination keeps trading and its prices drift away from the last external quote, often for hours. That is the pattern the documented design implies, since during closures the oracle draws on the venue's own order book. With the realized oracle unobserved, local trading is one process forming closed-session prices, not demonstrably the only one. Part of any weekend deviation is information that the external market prices only at its reopening, so the deviations are not mispricing, and with no external venue trading during a closure they are not arbitrage opportunities.

\textbf{Exploratory: weekend reopening.} An exploratory check, reported in the Internet Appendix, compares each weekend's final local premium with the external market's reopening gap (13 to 17 usable weekends per contract; weekends without trades in the last five minutes before reopening are excluded). The two mostly share a sign. For the euro, the local price ends the weekend closer to the reopening price than the stale reference does in 13 of 14 weekends, but every usable euro weekend falls before June: trading in the final minutes stops after May. For gold the direction is usually right but the magnitudes are noisy. For the yen, the local price ends closer to the reopening price in only 4 of 13 weekends, and in 9 of those 13 the final-minutes price rests on seven or fewer trades, so we draw no conclusion for the yen. For scale, the median absolute reopening gap over the usable weekends is 6.5, 23.6, and 31.8 basis points for the yen, euro, and gold. It is measured once per weekend at the reopening, whereas the closed-session premiums in Table~\ref{tab:execution-premium} pool every trade at every point in a closure, so the two are not directly comparable. With so few weekends, the comparison is consistent with local trading absorbing some weekend information; it is not evidence of predictive power or price discovery.

\section{Reference-Price Variation and Locally Formed Trading}\label{reference-price-variation-and-gold-destination-activity}

Sections~\ref{reference-price-variation-and-gold-destination-activity}--\ref{directionality-and-stability-diagnostics} turn from prices to trading activity: whether reference-price events and destination activity move together (H2), whether lagged reference events carry incremental information for activity (H3), and whether any such relation is directional (H3+). These analyses support the execution-price evidence of Section~\ref{sec:execution}.

\begin{figure}[t]
\centering
\includegraphics[width=\textwidth]{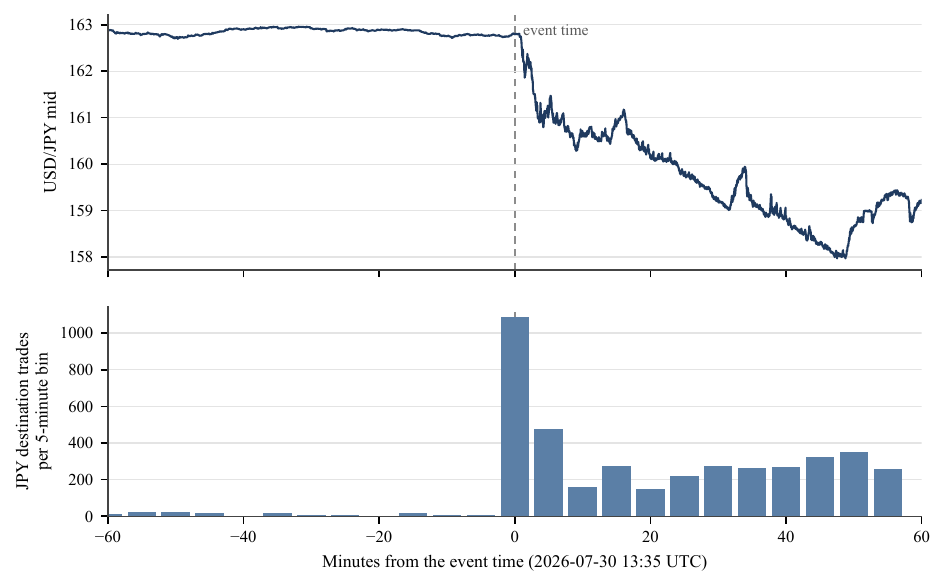}
\caption{\textbf{Illustration: the yen dislocation of 30 July 2026.} Upper panel: one-second USD/JPY mid quotes from the external reference market. Lower panel: distinct trades per five-minute bin on the yen destination contract. The vertical rule marks 2026-07-30 13:35 UTC, an event clock fixed on 13 August 2026 before the episode was analysed; it is not tied to any announcement and is not an official execution timestamp. USD/JPY falls about 1.3 percent within ten minutes and roughly 3 percent across the surrounding hours --- a sharp appreciation of the yen --- while destination trading rises from a pre-episode median near ten distinct trades per bin to 1,087. \emph{This episode is not used to identify the ordinary-sample relations reported in the main analysis.} The Internet Appendix reports a likelihood comparison for the episode that is conditional on the fitted ordinary model; it is a model check, not an identification design, and plays no role in the paper's conclusions.}
\label{fig:motivation}
\end{figure}

Figure~\ref{fig:motivation} shows the kind of episode that motivates these analyses: on 30 July 2026, after the estimation sample ends, a sharp USD/JPY move coincided with a jump in trading on the yen contract from about ten to more than a thousand distinct trades per five-minute bin. The figure is illustrative and is not used in estimation; the episode is examined separately as a conditional stress test (Internet Appendix).

External reference-price variation and gold's destination trading activity exhibit economically large contemporaneous and surrounding co-movement; it strengthens on the longer panel, and remains broad rather than becoming directionally asymmetric. Around reference events it takes the form of a short post-event response on an already elevated base.

The pairing is reference-side price variation --- absolute five-minute returns and their tail events --- against destination-side trading activity, a count of distinct trades; no reference-market volume or order-flow series is used.

\subsection{Event-tape evidence}\label{event-tape-evidence}

\textbf{Finding.} Gold's destination activity moves with its reference tail events, before, at, and after them; the currency contracts show little such dependence. The measures are correlations between the five-minute event indicators: \emph{same-bin} when both events fall in one bin, \emph{pre} and \emph{post} when the destination event comes 5 to 240 minutes before or after the reference event (averaged over those lags).

\begin{figure}[!htbp]
\centering
\includegraphics[width=\textwidth]{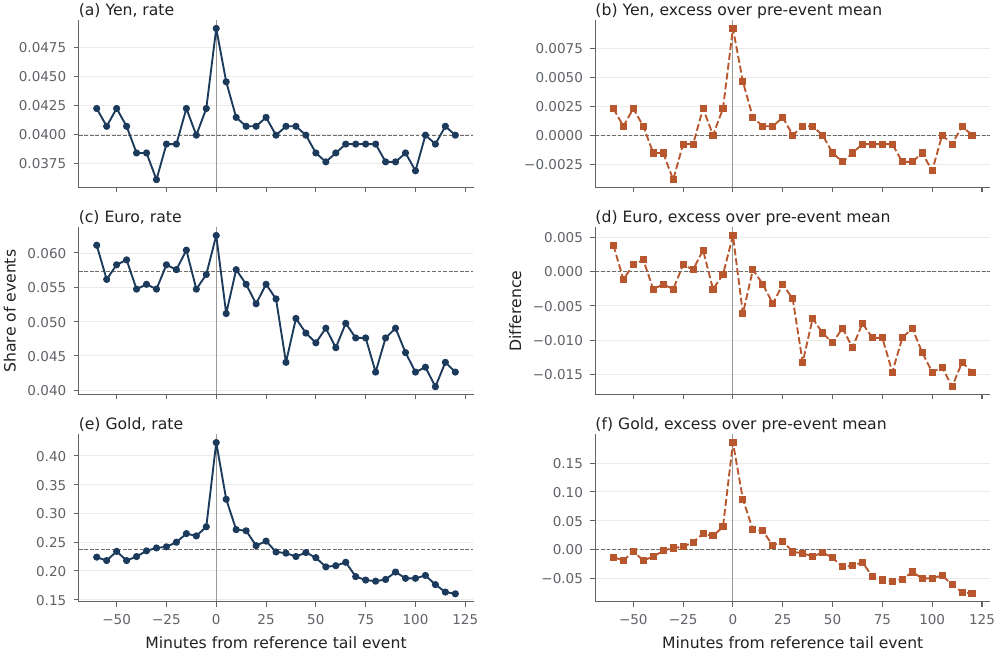}
\caption{\textbf{Destination activity around reference tail events.} Left column: share of reference tail events with a destination event at each lag, in minutes from the reference event. Right column: the same share minus its mean over lags $-60$ to $-10$ minutes (dashed line in the left column). February sample; 1,303 yen, 1,407 euro, and 1,005 gold reference events. At lag zero, 425 of gold's 1,005 reference events coincide with a destination event (0.42). Gold's activity is already elevated before the event and jumps at it; summed from lag $+5$, the excess stays positive for the first hour and turns negative over two hours (Section~\ref{state-like}). Vertical scales differ across contracts. The excess is descriptive, not causal; cumulative values by horizon are in the text.}
\label{fig:preanchor}
\end{figure}

\textbf{Gold.} Holding the February thresholds fixed, extending the panel to observable inception raises gold's same-bin correlation from 0.3520 to 0.3641 and its pre/post means from 0.1513/0.1435 to 0.1652/0.1596. Recalibrating thresholds on the longer panel raises the same-bin correlation further to 0.3758 and the pre/post means to 0.1851/0.1792; post-side positive-correlation mass is still only 96.8 percent of the pre side, so the dependence is not tilted towards the destination following the reference. Figure~\ref{fig:preanchor} shows where it sits in event time: gold's activity is already elevated before the reference event and rises further at and just after it. The February-versus-inception lead--lag comparison is in the Internet Appendix.

\textbf{Yen and euro.} The currency contracts are weak comparison cases in both samples, with inception-native same-bin correlations of 0.0308 and 0.0439 and pre-side means exceeding post-side means in each. The yen contract shows a small zero-lag excess but no broad dependence around it; gold is distinguished by both magnitude and persistence around zero. Extending exposure strengthens the co-movement without producing directional asymmetry.

\subsection{Timing: a short response on an elevated base}\label{state-like}

The relation does not depend on the event definition. On the continuous series, with no threshold involved, absolute reference returns and backward-looking one-hour reference volatility give the same broad persistence, correlating 0.546 and 0.499 with contemporaneous gold trade counts and 0.234 and 0.349 at two hours.

The event-centered profile (Figure~\ref{fig:preanchor}, February sample, 1,005 gold anchors) gives the timing. The baseline is gold's mean arrival rate over lags $-60$ to $-10$ minutes, 0.237 per anchor. Arrivals reach 0.42 at the anchor and average 0.2585 across six positive lags ($+5$, $+10$, $+15$, $+20$, $+30$, and $+60$ minutes), so the baseline is 91.8 percent of that positive-lag mean. Summing the excess over the baseline from lag $+5$ to a horizon $h$ gives $+0.087$ arrivals per anchor at 5 minutes, $+0.154$ at 15, $+0.170$ at 30, $+0.073$ at 60, and $-0.554$ at 120 minutes. The sign therefore depends on the horizon: the excess is positive for the first hour and turns negative only over two hours. The yen's excess is close to zero at every horizon ($+0.005$ to $-0.007$), and the euro's is negative at every horizon.

Gold's dependence is therefore a short post-event response on an already elevated base rather than a purely state-like relation. These are point values, without standard errors for overlapping event windows. Because reference events cluster and the profile is not adjusted for time of day or day of week, the pre-anchor window can contain activity related to earlier events or scheduled market openings, so the baseline is a descriptive benchmark rather than an untreated counterfactual. H2 concerns whether the two series move together, so it does not depend on this timing.

\subsection{The relation is not the destination's own envelope}\label{the-relation-is-not-the-destinations-own-envelope}

An envelope-preserving randomization rotates the reference tape within each calendar month by a nonzero whole number of observed days, preserving time of day, monthly event counts on both tapes, and within-month clustering, and breaking only the alignment between them. Across 1,000 fixed-seed draws, gold's observed positive-lag arrival rate of 0.2585 lies far above its null (p = 0.001, the resolution floor). Yen is also unusual, at p = 0.003, but at roughly a sixth of gold's magnitude, so statistical unusualness and economic magnitude separate here; euro is not, at p = 0.069. Null distributions are in the Internet Appendix.

\subsection{Common information}\label{economic-interpretation-1}

Gold's strongest measured association is contemporaneous: in the February sample, 425 of gold's 1,005 reference anchors (0.42) share their five-minute bin with a destination event; binning cannot order these, so this component carries no information about direction. The surrounding dependence is elevated on both sides of zero in both samples. This geometry fits a common information-arrival interpretation, in which reference-price variability and destination trading activity are two consequences of a shared information environment rather than two ends of a channel \citep{clark1973,tauchen1983}. \citet{andersen1996} is a caution as well as support: his evidence warns against treating observed trading activity as a one-for-one measure of latent information arrival, and we estimate no latent state. The interpretation organizes the geometry rather than identifying a channel.

The cross-contract contrast is the substantive result: under one broad reference architecture, one exposure's destination trading activity tracks its reference-price variation closely and two do not. Secondary cautions are in the Internet Appendix.

\subsection{Secondary: an ordered-history summary}\label{identification-boundaries-1}

As a secondary ordered-history summary, a bivariate exponential Hawkes representation gives gold an integrated reference-to-destination cross term of 0.20851 in the February benchmark and 0.20892 from inception, against 0.0000/0.0024 for yen and 0.0012/0.0048 for euro. This representation follows \citet{hawkes1971} and its use for foreign-exchange activity around known information arrivals by \citet{rambaldi2015}. The magnitude matches the descriptive cross-asset contrast. It is a fitted summary of ordered event histories, not a structural branching share or transmission effect.

The number is specification-sensitive. Under a stricter stacked specification combining multiscale reference-state controls with a run-onset destination event object, gold's fitted term falls from about 0.209 to 0.092 --- still far above the near-zero currency estimates, but the two specifications do not estimate the same event object, so the pair is not a confidence interval. The fitted temporal decay is likewise not robustly identified across specifications (Internet Appendix). The cross-asset contrast survives; the fitted magnitude and time scale do not, and we assign no trading mechanism to either.

\section{Incremental In-Sample Information in Lagged Reference Tail Events}\label{reference-information-conditional-on-the-local-record}

Once the destination's own recent record is observed, lagged reference tail events retain some incremental in-sample predictive content for destination activity in all three contracts, and wherever a reference-history coefficient is significant it is negative. Gold differs only in where that content sits: in the short window ($p=0.011$ from inception, $p=0.0002$ in the February sample), whereas for the currency contracts it sits in the medium window. The result is not robust to the definition of the activity outcome, and the content is measured within the estimation sample.

\subsection{Before the local record enters}\label{before-the-local-record-enters}

In a five-minute complementary log-log hazard with calendar-month effects and strictly lagged 5--60 and 65--240 minute history windows, but no lagged reference volatility or destination history, gold's short-window reference coefficient is +0.43780 from inception and +0.43530 in the February benchmark. Adding the lagged one-hour reference-volatility state reduces these terms by about three quarters, to +0.11129 (clustered SE 0.04078, p = 0.00635) and +0.11333 (SE 0.04017, p = 0.00478). Lagged volatility therefore absorbs most of the month-adjusted positive association before destination history enters, but does not create the later negative sign. Because lagged volatility is itself reference history --- its correlation with the short-window tail-event count is 0.80 for gold --- the test that follows concerns the information in reference \emph{tail events} beyond recent volatility, not reference history in general. Table~\ref{tab:conditioning} reports the compact C0--D0--D2 path; full medium-window and design diagnostics are in the Internet Appendix.

\subsection{After the local record enters}\label{after-the-local-record-enters}

\begin{figure}[!htbp]
\centering
\includegraphics[width=112mm]{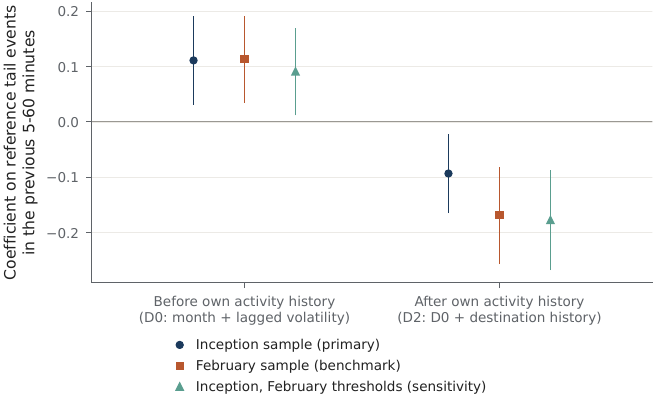}
\caption{\textbf{Gold's short-window reference coefficient before and after the destination's own history enters.} Coefficients on reference tail events in the previous 5--60 minutes in the activity hazard, with 95 percent intervals from UTC-day-clustered standard errors. D0 conditions on calendar month and lagged one-hour reference volatility; D2 also conditions on the destination's own lagged activity history. Inception sample (primary), February sample (benchmark), and the inception sample with February thresholds (threshold-scale check). In-sample estimates. Table~\ref{tab:conditioning} reports the coefficients and standard errors for the two samples and the D2 threshold check.}
\label{fig:conditioning}
\end{figure}

Adding the destination's own activity history over the same two windows moves gold's short-window term to $-$0.09316 (clustered SE 0.03659, p = 0.01089), with the medium window indistinguishable from zero; the benchmark gives the same conditioning pattern at larger magnitude, $-$0.16883 (SE 0.04487, p = 0.00017). Applying the old February thresholds to the inception panel gives $-$0.17737. The sign and the H3/H3+ classification are stable; the coefficient's magnitude varies with the event definition. Figure~\ref{fig:conditioning} shows the three threshold treatments.

\begin{table}[!htbp]
\centering
\caption{Conditioning path for GOLD short-window reference history}
\label{tab:conditioning}
\begin{threeparttable}
\small
\begin{tabular}{llrrrr}
\toprule
Sample & Conditioning set & Coefficient & Clustered SE & $p$-value & Model LL \\
\midrule
\multicolumn{6}{l}{\textit{Panel A. Primary: observable-inception panel}}\\
Inception & C0: month + F & 0.43780 & 0.04749 & $<0.0001$ & $-7{,}074.87$ \\
          & D0: C0 + lagged RV & 0.11129 & 0.04078 & 0.00635 & $-6{,}881.73$ \\
          & D2: D0 + O history & $-0.09316$ & 0.03659 & 0.01089 & $-6{,}099.88$ \\
\multicolumn{6}{l}{\footnotesize\hspace{1em}D2 vs.\ D1: $\Delta$LL $=8.66$ (2 df).}\\
\addlinespace
\multicolumn{6}{l}{\textit{Panel B. February benchmark}}\\
February & C0: month + F & 0.43530 & 0.05431 & $<0.0001$ & $-4{,}842.39$ \\
         & D0: C0 + lagged RV & 0.11333 & 0.04017 & 0.00478 & $-4{,}711.15$ \\
         & D2: D0 + O history & $-0.16883$ & 0.04487 & 0.00017 & $-4{,}141.36$ \\
\multicolumn{6}{l}{\footnotesize\hspace{1em}D2 vs.\ D1: $\Delta$LL $=20.40$ (2 df).}\\
\addlinespace
\multicolumn{6}{l}{\textit{Panel C. Threshold sensitivity}}\\
Inception / old q95 & D2: D0 + O history & $-0.17737$ & 0.04613 & 0.00012 & $-4{,}893.92$ \\
\bottomrule
\end{tabular}
\begin{tablenotes}[flushleft]\footnotesize
\item Notes: Entries are short-window (5--60 minute) reference-history coefficients. C0 excludes lagged RV and destination history; D0 adds the lagged one-hour reference RV; D2 adds destination histories over the same short and medium windows. Same-bin F is excluded. Covariance is clustered by UTC day. Adding RV reduces the short coefficient by 74.58\% from inception and 73.96\% in February while leaving it positive; the sign changes only after O history enters. Full medium-window, D1, exponential-history, run-onset, and collinearity diagnostics are in the Internet Appendix.
\end{tablenotes}
\end{threeparttable}
\end{table}

\textbf{Reference history retains incremental in-sample content in both samples.} Adding both reference-history terms to the destination-history-only model improves the log-likelihood by 8.66 from inception and by 20.40 in the benchmark, each on two degrees of freedom. What changes across the conditioning step is the sign of the short-window contribution, not the presence of dependence: the dependence remains, but it is not positive.

The longer panel moves the two kinds of evidence in opposite directions. Extending the panel to observable inception strengthens the H2 co-movement of Section~\ref{reference-price-variation-and-gold-destination-activity} but weakens the H3 conditional fit: the incremental improvement is 8.66 from inception against 20.40 in the February benchmark, positive in both.

\textbf{The comparison does not single out gold.} Table~\ref{tab:three-contract} reports the D2 model for all three contracts. For the yen and the euro, the significant reference term is in the medium window and is negative ($-0.05030$, $p=0.025$, and $-0.04989$, $p<0.001$, from inception), while their short-window terms are insignificant; gold's medium-window term is indistinguishable from zero in both samples. Adding reference tail-event history to the destination-history-only model (D1 to D2) improves the log-likelihood by 5.64, 8.67, and 8.66 from inception for the yen, euro, and gold, and by 5.08, 9.55, and 20.40 in the February sample. Adding the destination's own history (D0 to D2) improves it by far more: by 782 to 3,716 from inception. For every contract the destination's own record is by a wide margin the stronger predictor, and the incremental fit from reference tail events is small in absolute terms. The gains are nearly identical for the euro and gold from inception (8.67 and 8.66), so the evidence does not show that gold carries more incremental reference information than the euro. We do not report a joint cluster-robust test of the two reference terms in these models or an out-of-sample comparison of them; the held-out likelihood scores reported for the supplementary Hawkes analysis in the Internet Appendix are a separate exercise.

\begin{table}[!htbp]
\centering
\caption{Reference tail-event history after the destination's own history enters (D2), all three contracts}
\label{tab:three-contract}
\begin{threeparttable}
\small
\setlength{\tabcolsep}{4pt}
\begin{tabular}{lrrrrrrrr}
\toprule
 & \multicolumn{3}{c}{Short window (5--60 min)} & \multicolumn{3}{c}{Medium window (65--240 min)} & \multicolumn{2}{c}{$\Delta$LL} \\
\cmidrule(lr){2-4}\cmidrule(lr){5-7}\cmidrule(lr){8-9}
 & Coef. & SE & $p$ & Coef. & SE & $p$ & D1$\to$D2 & D0$\to$D2 \\
\midrule
\multicolumn{9}{l}{\textit{Inception (primary)}}\\
Yen & $+0.05089$ & 0.09013 & 0.572 & $-0.05030$ & 0.02244 & 0.025 & 5.64 & 3,716 \\
Euro & $-0.02428$ & 0.05893 & 0.680 & $-0.04989$ & 0.01261 & $<0.001$ & 8.67 & 2,656 \\
Gold & $-0.09316$ & 0.03659 & 0.011 & $+0.00805$ & 0.01921 & 0.675 & 8.66 & 782 \\
\multicolumn{9}{l}{\textit{February (benchmark)}}\\
Yen & $+0.03300$ & 0.18955 & 0.862 & $-0.05833$ & 0.02867 & 0.042 & 5.08 & 2,265 \\
Euro & $-0.09937$ & 0.07246 & 0.170 & $-0.05378$ & 0.02107 & 0.011 & 9.55 & 1,756 \\
Gold & $-0.16883$ & 0.04487 & $<0.001$ & $+0.00025$ & 0.02573 & 0.992 & 20.40 & 570 \\
\bottomrule
\end{tabular}
\begin{tablenotes}[flushleft]\footnotesize
\item Notes: Coefficients on reference tail events in the two lagged windows in the D2 complementary log-log hazard (calendar month, lagged one-hour reference volatility, and the destination's own history over the same windows). SE: UTC-day-clustered standard error. $\Delta$LL D1$\to$D2: in-sample log-likelihood gain from adding both reference-history terms to the destination-history-only model (two terms). $\Delta$LL D0$\to$D2: gain from adding destination history to the model without it. No joint cluster-robust test of the two reference terms and no out-of-sample comparison is reported. Gold's path from C0 to D2 is in Table~\ref{tab:conditioning}.
\end{tablenotes}
\end{threeparttable}
\end{table}

\textbf{Sensitivity to the outcome definition.} Gold's destination events are clustered: 69 percent occur in runs of consecutive event bins. Redefining the outcome as the onset of a run (644 onsets in the February sample) removes the reference-history contribution altogether: the short-window coefficient is $+0.01691$ ($p=0.68$), the medium-window coefficient $-0.01525$ ($p=0.33$), and a joint cluster-robust Wald test of the two terms gives $p=0.61$. The negative short-window coefficient is therefore a property of the bin-level outcome, and H3 for gold depends on how activity events are defined. Alternative lag weighting gives the same sign as the primary specification (Internet Appendix).

\subsection{How conditioning changes the reference term}\label{economic-interpretation-2}

Along the C0--D0--D2 path, gold's short-window reference coefficient falls from +0.43780 to +0.11129 when lagged reference volatility enters and turns to $-$0.09316 when the destination's own history enters. Most of the month-adjusted positive association is therefore shared with recent reference volatility, and the remainder changes sign once persistent local activity is conditioned on; the external record stays incrementally informative, but negatively. Because conditioning on lagged values of the outcome absorbs shared variance by construction, the path describes conditional information, not mediation, suppression, or inhibition.

The run-onset result narrows the reading of the negative term. If the destination's history mattered only because it marks a burst already in progress, restricting the outcome to onsets should restore a positive reference contribution. It does not: the contribution disappears altogether (joint $p=0.61$), so the negative term is a property of the bin-level outcome rather than of the onset of activity. It is also not unique to gold, since the currency contracts carry negative medium-window terms.

Two strands of literature support treating recent destination activity as a state variable rather than a mechanical lag of the outcome: transaction intensity is strongly persistent and modelable in its own right \citep{engle1998}, and latent-factor intensity models make the local activity state an explicit object, separately identified from a common latent component \citep{bauwens2006}. The second citation also cuts the other way: the premise of their stochastic conditional intensity model is that an intensity explained entirely by observable process history is questionable, and their NYSE application finds significant evidence for a joint latent factor. Our conditioning set is observable, so H3 describes what the destination's observed recent activity absorbs; a latent common component may remain. A related finding in foreign-exchange microstructure --- that a market's own transaction record can carry information public variables do not \citep{evans2002} --- is consistent with this, but the analogy is loose and confined to that market: their observable is signed order flow in FX, ours is a trade-count intensity in a different venue.

\subsection{Specification}\label{identification-boundaries-2}

Inference uses UTC-day-clustered covariance throughout. The controls are calendar month and lagged reference volatility; the models include no time-of-day, day-of-week, or reference-session controls. Because both reference volatility and destination trading tend to rise around market openings and scheduled announcements, part of the measured timing may reflect such intraday and weekly patterns. Local independence in the sense of \citet{didelez2008} is not reported as a finding, because the estimated term does not vanish and the five-minute lattice carries contemporaneous ties that the framework assumes away. Technical diagnostics are in Table~\ref{tab:conditioning} and the Internet Appendix.

\section{Directionality and Stability Diagnostics}\label{directionality-and-stability-diagnostics}

The Hawkes and hazard models give gold reference terms of opposite sign, and the difference lies in what each conditions on. The Hawkes cross term is positive by construction --- each excitation term is estimated as the square of an unrestricted parameter --- and its primary form has no reference-volatility state and no seasonality (an intraday-offset variant in the Internet Appendix gives a similar gold cross term, 0.200). It therefore attributes to reference events activity that the hazard model assigns to recent reference volatility and to the destination's own record. The hazard coefficient is the more conditional of the two, and the negative sign it finds is outside the Hawkes parameter space; the yen's Hawkes estimate sits on that boundary.

The most direct evidence on direction comes from reversing time. Reversing both event tapes within maximal runs of the reference-observability indicator raises gold's cross term from 0.209 to 0.27982 in the February sample and to 0.25598 from inception; the currency contracts show the same qualitative pattern at small magnitudes. The transformation preserves duration, event counts, per-run counts, within-stream gap multisets, lattice membership, and same-bin coincidences, changing only within-run order, and all stated invariance checks are satisfied in both samples. A term that measured reference events exciting later destination activity would be expected to shrink when that order is reversed; gold's grows. The fitted cross term thus summarizes the timing geometry already visible in the broad lead--lag envelope of Section~\ref{reference-price-variation-and-gold-destination-activity}, not a directional channel. The diagnostic carries no p-value, and it is not independent of that envelope.

As a summary statistic, the Hawkes term is well separated from zero for gold only. A 500-draw parametric bootstrap from the fitted February-sample model gives a 95 percent interval for gold's reference-to-destination term of 0.161 to 0.257 (point estimate 0.209); the yen and euro intervals include zero. The reverse term, from destination events to reference events, is 0.094 for gold, 0.028 for the euro, and 0.002 for the yen; because the reference market cannot receive destination order flow, it measures common timing absorbed by the fitted terms rather than feedback.

The term attenuates over time, less so from inception. Under a 50-percent wall-clock split with lagged reference volatility included, gold's first- and second-half cross terms are 0.18040 and 0.02249 in the February sample and 0.15876 and 0.09545 from inception. The sharp February-sample decline may partly reflect a few very active weeks, and because the split date moves with the economic time origin, the half-sample results are hard to compare across the two samples. Holding the original five forward test intervals fixed, extra pre-February training does not strengthen the forward score (Internet Appendix). Likelihood levels under different event orderings are not comparable as a test.

For the currency contracts, thresholds fixed on the first 40 percent of each panel may place most events within their March activity episode, so their weak dependence may partly reflect the event definition rather than the assets. Fitted-model internals are in the Internet Appendix.

\section{Discussion: What Engineered Price Integration Does and Does Not Integrate}\label{discussion}

\textbf{Reference integration and market development are separate outcomes.} The three contracts share a deployer, a documented reference architecture, and an external price proxy that tracks the documented feed benchmarks closely; the realized onchain oracle updates are not observed. They do not share a trading process. Gold became a broadly active market within weeks; the yen and euro contracts remained episodic, with most five-minute bins empty in their first partial month and a single March expansion that largely receded. A contract can therefore import the price of an internationally traded exposure without importing the market that usually surrounds it. In the cross-listing setting of \citet{werner1996}, local trading is itself a constituent of the link between venues. Here the link is engineered, and the evidence shows what accompanies it: close price alignment while the external market is open, but not necessarily an active market; participation developed for gold and not for the currency contracts.

\textbf{When the reference closes, prices move away from the last external quote.} While the external market is open, execution prices sit within a few basis points of the contemporaneous external quote. When it closes, the venue keeps trading and its prices move away from the last imported quote, by roughly two to six times the open-session deviation, for hours, and by amounts that vary sharply from one weekend to the next. The external market supplies a live reference only during its session; demand to trade the exposure does not stop when that supply does. Over the few weekends available, local weekend moves usually share the sign of the external reopening gap, most clearly for the euro; the yen's usable weekends are too thinly traded to draw a conclusion. This is consistent with local trading absorbing some weekend information, not evidence that the venue leads price discovery.

\textbf{Why the contracts differ.} Gold's broad activity and the currency contracts' intermittency coexist under one architecture and one event clock: the three reference markets share their most extreme five-minute moves at very different amplitudes, and their destination responses still diverge. This is consistent with evidence that cross-market information travels in layers rather than as a single channel \citep{gong2023}, and with the destination's own state conditioning how a reference disturbance appears locally. Plausible channels for the divergence include the exposure type itself, the volatility and information environment of the underlying reference market, a pre-existing participant base, the fee regime, collateral and margin conditions, venue-local liquidity supply, and routing or order-splitting behavior. The contracts differ in several of these at once, so the evidence does not distinguish among them. A review of the official sources found no points, airdrop, liquidity-mining, competition, or subsidy program attached to these contracts during the sample, a bounded negative search result.

\textbf{Dependence is not propagation.} Gold shows the strongest co-movement between reference-price variation and activity, and also why such co-movement should not be read as transmission --- the distinction between interdependence and contagion that \citet{forbes2002} drew for crisis correlations, here at high frequency and for activity rather than returns. Its activity is already elevated before reference events, its relation to lagged reference events reverses sign once the destination's own record is conditioned on and vanishes for burst onsets, and its fitted excitation term grows when event order is reversed. For all three contracts, lagged reference events add little once the venue's own history is known. The co-movement is consistent with a shared information environment filtered through each market's own state; it does not reveal a channel from the reference market to local trading. What is robust across samples, threshold levels, and specifications is the heterogeneity itself: gold apart from both currency contracts. The yen shows the converse case. Its ordinary-sample dependence is economically near zero, yet the episode in Figure~\ref{fig:motivation} pairs a sharp external move with a surge in destination trading. Weak ordinary-time dependence can coexist with a large co-reaction in a stress episode.

\textbf{Implications for contract design and market monitoring.} Agreement between an external price proxy and the documented feed benchmarks speaks to the inputs the reference is designed to follow, not to the realized oracle path and not to integration: the relevant measure is how far the contract's own execution prices sit from the external reference, reported separately for hours when the external market is open and closed. Closed-session deviations are a feature of continuous trading against a session-based reference, so the fallback rule that governs the oracle in those hours deserves scrutiny alongside the live feed. Reference alignment and destination-market development are distinct dimensions: a closely linked contract need not develop an active local market, and its activity response to a reference shock says little about the direction of any relation between them. Both should be monitored separately. Whether the gap between them narrows as a destination market ages is open: the panel covers each contract's first months, and repeating these measurements over a longer market life would show whether local participation converges or remains a distinct property of the destination venue.

\textbf{Limitations.} The comparisons are descriptive: sessions are scheduled rather than assigned, and no causal effect of the architecture is estimated. We do not observe the realized onchain oracle updates, so execution prices are compared with an external quote series rather than with the oracle the contracts actually used, and the documented fallback cannot be verified or credited with any measured deviation. The external reference is a bid quote, so every premium includes about half the external spread. The execution-price sample starts on 1 February 2026 rather than at each contract's first trade, and reference-data gaps remove 7 percent of gold's open-session trades. The weekend reopening comparison rests on 13 to 17 usable weekends per contract. On the activity side, event-time excess is reported without standard errors; the hazard models omit time-of-day, day-of-week, and reference-session controls; results are sensitive to the event definition, including run onsets and threshold calibration; and we report no robustness to trailing or month-specific activity thresholds, higher or continuous return measures, or exclusion of the most active weeks. Activity is measured in trade counts, which can rise with order splitting or automated trading without broader participation. Finally, the evidence covers three contracts on one venue that differ in underlying, scale, and fee regime, and applies to these markets only.

\section*{Declaration of competing interest}
No competing interests are declared.

\section*{Data availability}
The study uses public data from three sources. (i) Destination trades: individual onchain fill records for the three Hyperliquid HIP-3 contracts, obtained from a public archive of Hyperliquid fills (SQD) and reconciled against an alternative public candle source. (ii) External reference prices: Dukascopy minute bid quotes for USD/JPY, EUR/USD, and XAU/USD. (iii) Documented reference feeds: Pyth benchmark price bars for the same pairs, retrieved off-chain from Pyth's public benchmark service and used only to check alignment between the external series and the documented feeds. Realized onchain oracle updates for these contracts were not used in any analysis in this paper. Derived series and the code that constructs them are available from the author upon reasonable request.

\clearpage
\bibliographystyle{elsarticle-harv}
\bibliography{bibliography}
\end{document}